%% file: paper.tex
\documentclass[11pt,a4paper]{article}

\usepackage[utf8]{inputenc}
\usepackage[T1]{fontenc}
\usepackage[english]{babel}
\usepackage{amsmath,amssymb,amsfonts}
\usepackage{graphicx}
\usepackage{booktabs}
\usepackage{authblk}
\usepackage{geometry}
\usepackage{xcolor}
\usepackage{caption}
\usepackage{subcaption}
\usepackage{enumitem}
\usepackage{tikz}
\usetikzlibrary{arrows.meta,positioning,fit,backgrounds,shapes.geometric,calc}
\usepackage{algorithm}
\usepackage{algpseudocode}
\usepackage[hidelinks]{hyperref}

\newcommand{\Ident}{\mathbb{I}}
\newcommand{\ket}[1]{\lvert #1 \rangle}
\newcommand{\bra}[1]{\langle #1 \rvert}
\newcommand{\Tr}{\mathrm{Tr}}
\newcommand{\xhat}{\hat{x}}
\newcommand{\nshots}{n_{\mathrm{shots}}}
\newcommand{\gbar}{\bar{\gamma}}

\definecolor{qteal}{RGB}{0,105,124}
\definecolor{qtealbg}{RGB}{224,241,242}
\definecolor{cgray}{RGB}{90,90,90}
\definecolor{cgraybg}{RGB}{235,235,235}
\definecolor{qaccent}{RGB}{200,60,50}

\title{\textbf{A diffusion model based on quantum-channel corruption: Application to oral cancer images}}

\author[1]{Ada Nu\'evalos-Gadea}
\author[1,*]{Yolanda Vives-Gilabert}
\author[2]{José V. Bagán}
\author[1,3]{Jos\'e D. Mart\'in-Guerrero}

\affil[1]{Intelligent Data Analysis Laboratory (IDAL), Departament d'Enginyeria Electrònica, ETSE-UV, Universitat de Val\`encia, Spain}
\affil[2]{Professor Emeritus of Oral Medicine, Universitat de Val\`encia,  Spain }
\affil[3]{Valencian Graduate School and Research Network of Artificial Intelligence (ValgrAI), Valencia, Spain}
\affil[*]{Corresponding author}
\date{}

\begin{document}

\maketitle

\begin{abstract}
\noindent
Severe data scarcity and high morphological heterogeneity pose major challenges to training deep learning models for medical imaging. While standard diffusion models rely almost exclusively on additive Gaussian noise for mathematical convenience, we investigate whether quantum noise, traditionally viewed as an obstacle inherent to current quantum computers, can serve as a physically motivated degradation mechanism for generative synthesis. We introduce a quantum-inspired diffusion model whose forward process simulates a pixel-wise, single-qubit depolarizing channel and evaluate it against a standard Gaussian baseline. Because this quantum corruption is discrete, stochastic, and pixel-dependent, it lacks a separable additive residual, making standard Gaussian samplers inapplicable; we therefore adapt two restoration algorithms from the Cold Diffusion framework to navigate the reverse generative trajectory under severe data constraints. The approach is applied to oral cancer images.

To address data scarcity, both the classical reference and the quantum-inspired model use transfer learning: an identical U-Net backbone is pre-trained on a broad corpus of general intraoral images (6{,}266 images) and subsequently fine-tuned on a clinical set of oral squamous cell carcinoma photographs (517 images from 337 patients). Generative performance is assessed with Fr\'echet Inception Distance (FID), Kernel Inception Distance (KID) and CLIP Maximum Mean Discrepancy (CMMD), computed under a bootstrap resampling protocol and complemented by qualitative inspection. 

The classical diffusion model obtains lower quantitative scores on all three metrics (test FID 199.2 vs.\ 232.0), indicating a closer match to the empirical image distribution captured by the evaluation protocol. Nevertheless, the quantum-inspired model resolves the reverse trajectory and generates structurally coherent and chromatically consistent samples in a real, heterogeneous clinical image domain. Moreover, since quantum computers are inherently noisy, this otherwise undesirable characteristic makes the forward diffusion step a natural fit for quantum hardware.

In the selected inference configuration, the quantum approach requires fewer reverse-process evaluations, yielding $1.85$ s per image compared with $3.8$ s for the classical diffusion sampler used in the reference model. Overall, these results support the feasibility of using a depolarizing-channel-based corruption process as an operational degradation mechanism for diffusion-style generation. The proposed quantum-inspired formulation opens a methodological path for exploring quantum-noise-driven corruption processes in visually complex and data-scarce medical imaging settings.
\end{abstract}


\vspace{0.5em}

\section{Introduction}

Deep learning has become the dominant paradigm for problems characterised by high-dimensional data and non-linear relationships, and its impact on medical image analysis has been especially pronounced \cite{goodfellow2016,litjens2017}. Nevertheless, these advances rest on a premise that is rarely satisfied in the clinical setting: the availability of large, balanced and representative datasets \cite{esteva2019,kaissis2020}. Legal and ethical restrictions on data access, the need for expert annotation, and inter-observer variability substantially reduce the amount of usable data \cite{kaissis2020,willemink2020}. This becomes critical in pathologies with high visual complexity, where diversity of patterns is essential for robust learning \cite{esteva2019}.

Oral cancer is a paradigmatic example. With roughly 390{,}000 new cases registered worldwide in 2022 \cite{iarc2022}, its public-health burden is considerable, and early detection is decisive for patient prognosis \cite{warnakulasuriya2021,gonzalez2022}. Yet the available datasets are small and markedly heterogeneous: lesions may present disruptive alterations in texture, colour and shape, often with aggressive or deformed appearances that coexist with anatomical structures such as the tongue, mucosa or teeth. This combination of irregular morphology and data scarcity hinders the direct application of traditional discriminative models \cite{gonzalez2022,vinay2025}.

Generative models offer a conceptually distinct route to the data-scarcity problem. Rather than modelling decision boundaries, they characterise the full distribution of the data domain, enabling the synthesis of new instances that preserve the statistical coherence of the original set and extend its representation towards sparsely sampled regions of the latent space \cite{cao2025,luo2022}. This extends conventional data-augmentation strategies, which rely on superficial transformations of existing samples, by explicitly modelling the variability inherent to the clinical domain \cite{chen2022,kazerouni2023}. Generative adversarial networks (GANs) marked an early advance in data synthesis, but their instability and tendency to mode collapse restrict their usefulness where diversity is essential \cite{goodfellow2014}; normalizing flows optimise likelihood explicitly but their architectural constraints have limited their adoption for high-resolution images \cite{rezende2015,papamakarios2021}. More recently, denoising diffusion probabilistic models have proven superior at modelling complex distributions, producing images of high fidelity with stable training \cite{dhariwal2021,ho2020}, which has driven their rapid adoption in medical imaging \cite{luo2022,kazerouni2023}.

In parallel, quantum machine learning (QML) has grown rapidly, driven by the development of noisy intermediate-scale quantum (NISQ) devices \cite{bharti2022,wittek2014}. In its usual formulation, the progressive degradation of the signal in diffusion models is implemented through the addition of Gaussian noise, a choice motivated primarily by mathematical tractability \cite{luo2022}. This is, however, not the only way to model the uncertainty of the corruption process. Real quantum systems exhibit information-loss dynamics governed by physically grounded noise channels, among which the depolarizing channel stands out for describing an evolution towards the state of maximum uncertainty in a manner conceptually different from additive Gaussian noise \cite{nielsen2010}. Incorporating this type of noise into the diffusion process has begun to be explored in recent hybrid quantum--classical or fully quantum proposals \cite{parigi2024,chen2024,parigi2025}. Nevertheless, the literature records only a limited number of quantum-inspired diffusion models, and the few existing proposals have mostly been restricted to synthetic environments or simplified benchmark datasets, omitting evaluation in scenarios of high structural complexity.

Against this background, this work investigates whether a corruption process derived from the dynamics of a depolarizing quantum channel can be used as the forward mechanism of a diffusion-style generative model for oral cancer lesion image synthesis. The aim is to assess whether this physically motivated, non-Gaussian degradation can be learned and inverted in a real clinical domain characterised by high visual heterogeneity and severe data scarcity. 

To evaluate this question, we introduce a quantum-inspired diffusion variant in which the standard Gaussian forward process is replaced by a classically simulated, pixel-wise depolarizing-channel corruption. A classical Gaussian diffusion model is used as a performance reference, allowing both approaches to be analysed under the same data regime, U-Net backbone, transfer-learning strategy and evaluation protocol. Since the proposed corruption is stochastic, discrete and dependent on the original pixel value, the reverse trajectory cannot be obtained with standard Gaussian-diffusion sampling rules; instead, it is defined through restoration procedures adapted from the Cold Diffusion framework~\cite{bansal2022colddiff}. 

Both models are first pre-trained on general intraoral images and subsequently fine-tuned on a limited clinical dataset of oral squamous cell carcinoma photographs. Generative quality is assessed quantitatively using Fr\'echet Inception Distance (FID), Kernel Inception Distance (KID) and CLIP Maximum Mean Discrepancy (CMMD), under a bootstrap resampling protocol, and qualitatively through visual inspection of the generated samples.

The remainder of the paper is organised as follows. Section~\ref{sec:datasets} describes the datasets used to benchmark the classical and quantum-inspired diffusion methods, which are presented in Section~\ref{sec:methods}. The results are presented and discussed in Section~\ref{sec:results}. Finally, Section~\ref{sec:conclusions} draws the main conclusions and outlines potential avenues for future work.

\section{Datasets}
\label{sec:datasets}
\begin{figure}[htbp]
    \centering

    \begin{subfigure}[t]{0.95\textwidth}
        \centering
        \includegraphics[width=\textwidth]{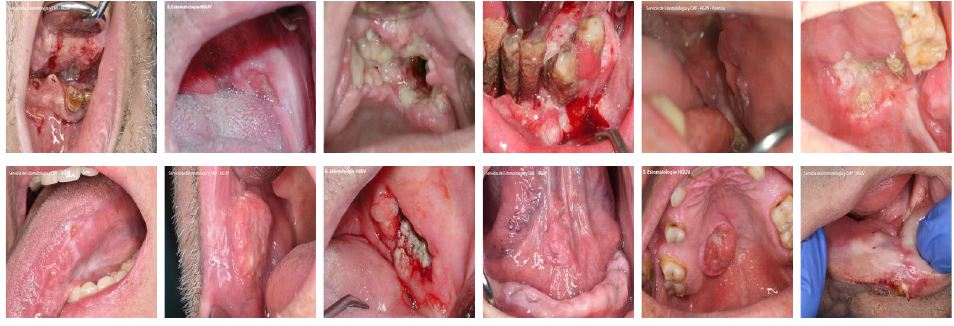}
        \caption{Oral cancer lesion dataset.}
        \label{fig:oral-cancer-dataset}
    \end{subfigure}

    \vspace{0.3cm}

    \begin{subfigure}[t]{0.95\textwidth}
        \centering
        \includegraphics[width=\textwidth]{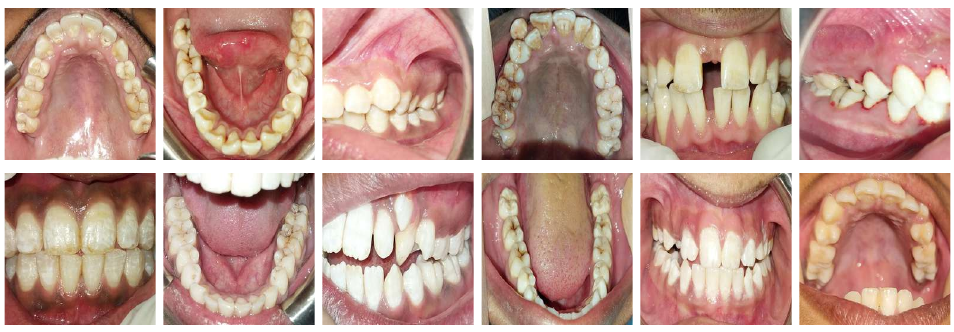}
        \caption{General intraoral dataset.}
        \label{fig:general-intraoral-dataset}
    \end{subfigure}

    \caption{Representative samples from the two datasets employed in this study. The target dataset comprises clinical images of oral cancer lesions acquired across diverse anatomical sites and clinical presentations, whereas the auxiliary dataset contains standard intraoral views used to support model pre-training before adaptation to the target clinical domain.}
    \label{fig:dataset-examples}
\end{figure}

The target domain comprises 517 clinical images of patients histologically diagnosed with oral squamous cell carcinoma, provided by the Stomatology and Maxillofacial Surgery Service of the Hospital General Universitari de Val\`encia (Spain). Patients were diagnosed following the criteria of Warnakulasuriya et al.\ \cite{warnakulasuriya2007}. All images have been de-identified using a study-specific code that is not linked to patient identity in the released dataset, in compliance with the General Data Protection Regulation (GDPR). The set is markedly heterogeneous, as shown in Figure~\ref{fig:dataset-examples} (a); lesions span six anatomical locations (tongue, buccal mucosa, gingiva, floor of the mouth, palate and lips) and four clinical types (erythroleukoplakia, ulcerated, exophytic and mixed), in both early and advanced stages. It contains images from 337 patients, with between 1 and 16 images per patient. Such diversity makes the generative task particularly challenging, as the model must capture a broad range of anatomical contexts and lesion appearances from a limited number of training examples.

All images were resized to $256\times256\times3$ and normalised to $[-1,1]$. The dataset was split at the patient level (approximately 70\%/15\%/15\% for training/validation/test) to prevent data leakage and to ensure that evaluation reflects generalisation to unseen patients (Table~\ref{tab:cancer-split}). Given the small training set, offline data augmentation expanded the training partition by a factor of ten (from 362 to 3{,}620 images), applying stochastic geometric (horizontal/vertical flips, rotations up to $\pm20^\circ$, scaling $0.90$--$1.10$, translations up to 5\%), photometric (brightness/contrast up to 10\%), colour (hue/saturation up to $\pm5$) and texture (mild Gaussian blur) transformations \cite{cossio2023}. The objective of augmentation was to expose the models to a broader range of plausible visual variations during training while preserving the underlying clinical characteristics of the lesions. Validation and test sets were left unmodified.

\begin{table}[htbp]
\centering
\caption{Patient-level partition of the oral cancer dataset before and after data augmentation.}
\label{tab:cancer-split}
\begin{tabular}{lrrr}
\toprule
Subset & Patients & Original images & Augmented images \\
\midrule
Training   & 235 & 362 & 3{,}620 \\
Validation & 50  & 74  & 74 \\
Test       & 52  & 81  & 81 \\
\midrule
Total      & 337 & 517 & 3{,}775 \\
\bottomrule
\end{tabular}
\end{table}

Besides, as diffusion models require far more data than the clinical set provides, an auxiliary corpus of 6{,}266 general intraoral images was used for pre-training. As illustrated in Figure~\ref{fig:dataset-examples} (b), these publicly available photographs cover five clinical views: maxillary and mandibular occlusal, left and right buccal, and frontal \cite{ather2025}. The regularity of this set --- consistent backgrounds, controlled illumination, and absence of visible pathology --- makes it well suited for learning basic representations of the oral cavity before specialising to the clinical domain. Images were resized to $256\times256\times3$, using the dataset's original split (5{,}011/627/628 for training/validation/test).

\section{Methods}
\label{sec:methods}

\subsection{Diffusion models}
\subsubsection{Main approach}
Diffusion models define a two-stage generative process in which data are progressively corrupted through a forward process and a neural network learns the corresponding reverse denoising process \cite{ho2020,sohl2015}. Given a data sample $x_0$, the forward Markov chain produces increasingly degraded variables $x_t$ over $T$ steps, eventually approaching a simple prior distribution. In the standard Gaussian formulation of denoising diffusion probabilistic models (DDPMs) \cite{ho2020}, the forward step is \[ q(x_t \mid x_{t-1}) = \mathcal{N}(x_t; \sqrt{1-\beta_t}\,x_{t-1}, \beta_t \Ident), \] with a variance schedule $\{\beta_t\}$ that drives the marginal distribution towards an isotropic Gaussian at $t=T$. Owing to the closure of Gaussians under composition, the corrupted sample admits the closed form \[ x_t = \sqrt{\bar{\alpha}_t}\,x_0 + \sqrt{1-\bar{\alpha}_t}\,\epsilon, \] with $\bar{\alpha}_t=\prod_{s\le t}(1-\beta_s)$ and $\epsilon\sim\mathcal{N}(0,\Ident)$. The network $\epsilon_\theta$ is trained to predict the injected noise by minimising \[ \mathcal{L} = \mathbb{E}_{x_0,t,\epsilon} \left[ \lVert\epsilon-\epsilon_\theta(x_t,t)\rVert^2 \right]. \] At inference time, samples are drawn by iteratively denoising from the prior using either the stochastic DDPM sampler \cite{ho2020} or the deterministic, accelerated Denoising Diffusion Implicit Model (DDIM) sampler \cite{song2021}.

\subsubsection{Generalised diffusion and Cold Diffusion}
\label{sec:cold-diffusion}
A separate line of work asks whether the diffusion framework itself requires the forward process to be additive Gaussian noise. Bansal et al.\ \cite{bansal2022colddiff} answer this negatively with \emph{Cold Diffusion}, showing that the forward operator can be replaced by an arbitrary, even deterministic, image degradation $D(x_0,t)$ --- blurring, masking, pixelation, or any other transform --- provided a restoration network $R_\theta$ is trained to predict the clean sample, $\hat{x}_0=R_\theta(x_t,t)$, directly from the degraded one, rather than a noise residual. Because such degradations generally have no well-defined ``inverse noise'' to subtract, Bansal et al.\ propose two generic sampling algorithms to walk the reverse trajectory using only the restoration network and the (known) forward operator: a naive scheme that alternates a clean-image prediction with a fresh re-application of $D$ at the next timestep, and an improved scheme that additionally subtracts and re-adds the degradation predicted at consecutive timesteps to curb the accumulation of restoration error. This framework is directly relevant here: the depolarizing-channel corruption studied in this work is precisely of the kind Cold Diffusion targets --- stochastic, discrete, and coupled to the pixel value rather than a separable additive noise term --- and Section~\ref{sec:quantum-model} adapts both of these sampling algorithms to define the inference procedure used by the quantum-inspired model.

\subsubsection{Quantum foundations and quantum-inspired diffusion}
\begin{figure}[htbp] 
\centering \includegraphics[width=0.41\columnwidth]{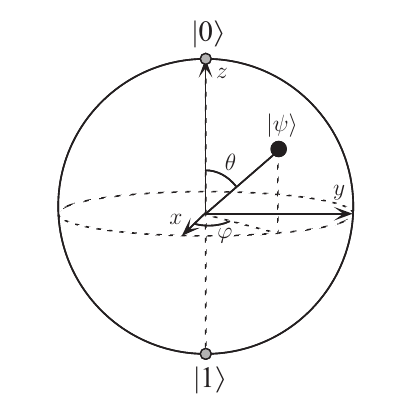} 
\caption{Bloch-sphere representation of a pure qubit state $\lvert\psi\rangle$, defined by the polar angle $\theta$ and the azimuthal angle $\varphi$. The computational basis states $\lvert0\rangle$ and $\lvert1\rangle$ correspond to the north and south poles, respectively.} 
\label{fig:bloch_sphere} 
\end{figure}

A qubit pure state is represented as a point on the Bloch sphere, as illustrated in Figure~\ref{fig:bloch_sphere}. Its general form is given by $\ket{\psi}=\cos(\theta/2)\ket{0}+e^{i\varphi}\sin(\theta/2)\ket{1}$ where $\theta$ and $\varphi$ denote the polar and azimuthal angles, respectively. 

Mixed states are instead described by density matrices $\rho$. Open-system dynamics are modelled by quantum channels: trace-preserving, completely positive maps $\mathcal{E}(\rho)$ that describe the evolution of a (possibly mixed) quantum state under interaction with its environment. The depolarizing channel is a canonical example, contracting the Bloch vector towards the centre of the sphere with probability $p$,
\begin{equation}
\mathcal{E}(\rho) = (1-p)\,\rho + p\,\frac{\Ident}{2}, \qquad p \in [0,1],
\label{eq:depolarizing-general}
\end{equation}
interpolating between the original state ($p=0$) and the maximally mixed state $\Ident/2$ ($p=1$), which acts as an invariant fixed point of the channel \cite{nielsen2010,breuer2002}. Measurement outcomes follow the Born rule, $P(i)=\Tr(M_i\,\rho)$. 

From the perspective of diffusion modelling, the depolarizing channel is of interest because it defines a progressive information-loss process driving quantum states towards a unique maximum-uncertainty limit. Although this mechanism differs fundamentally from additive Gaussian corruption, both processes can be interpreted as transformations that gradually reduce the information content of the original signal. Consequently, the depolarizing channel represents a physically motivated alternative to additive Gaussian corruption, an idea that has recently been explored in quantum diffusion models employing depolarizing-noise processes \cite{parigi2024,chen2024}.

These ideas have inspired a growing body of quantum and hybrid diffusion models \cite{parigi2024,chen2024,parigi2025,cacioppo2023,kolle2024,zhang2024,defalco2024}. Existing proposals have explored quantum implementations of the diffusion process, quantum denoising models, and hybrid quantum-classical architectures. Most reported studies, however, remain confined to synthetic datasets, low-dimensional quantum systems, or proof-of-concept benchmark settings. 

The application of quantum-noise-inspired diffusion processes to real, visually complex and data-scarce clinical image-generation problems remains limited. This work contributes to this setting by evaluating a depolarizing-channel-based corruption process within a diffusion model for synthesis of real images of oral cancer lesions.

\subsection{Diffusion network architecture}
The main focus of this paper is on the forward step of the diffusion process. To ensure that observed differences are attributable exclusively to the diffusion formulation and not to model capacity, all models evaluated in this study share an identical U-Net backbone \cite{ronneberger2015}. The network processes $256\times256$ RGB images, is conditioned on the diffusion step $t\in\{1,\dots,T\}$ with $T=1000$, and contains 15.81\,M trainable parameters. The time step is encoded through a 32-dimensional sinusoidal projection followed by two Sigmoid Linear Unit (SiLU)-activated linear layers producing a 128-dimensional embedding injected into every residual block. The encoder comprises four down blocks with channel progression $\{32,64,128,256\}$; the two deepest blocks interleave self-attention modules after each residual block, restricting the quadratic cost of attention to the lowest resolutions ($64^2$ and $32^2$). A bottleneck at $32\times32$ with 256 channels and interleaved self-attention concentrates the representational capacity, and a symmetric decoder with skip connections reconstructs the full resolution.

\subsection{Implementation of diffusion models}
Both the classical and quantum-inspired models were first pre-trained on the general intraoral image dataset and subsequently fine-tuned on the oral cancer dataset. Their forward corruption processes, training objectives, and inference procedures are described separately below.
\subsubsection{Classical model}
The classical reference model used in this paper is a standard DDPM based on progressive Gaussian corruption. The forward Markov chain uses \(T=1000\) steps, regulated by a linear variance schedule from \(\beta_1=10^{-4}\) to \(\beta_T=0.02\). During training, given a clean image \(x_0\), a timestep \(t\), and Gaussian noise \(\epsilon\), the U-Net estimates the injected noise by minimising 
\begin{equation} \mathcal{L}_{\mathrm{MSE}} = \mathbb{E}_{x_0,t,\epsilon} \left[ \|\epsilon-\epsilon_\theta(x_t,t)\|^2 \right]. 
\label{eq:classical-loss} 
\end{equation} 

Pre-training on the general intraoral corpus was carried out from scratch for 200 epochs with batch size 32, Adam (\(\mathrm{lr}=10^{-4}\)) and mixed precision. 

Fine-tuning on the oral cancer domain initialised the network from the selected pre-trained checkpoint and updated all weights for 200 epochs (batch size 32, gradient accumulation over 6 iterations), with an initial learning rate of \(10^{-5}\) annealed by a cosine schedule down to \(10^{-7}\). For the clinical domain, inference was performed with the stochastic DDPM sampler using 200 reverse steps.

Throughout both pre-training and fine-tuning, training and validation losses were monitored together with FID, KID, and CMMD scores computed from generated samples, following the evaluation protocol described in Section~\ref{sec:evaluation_protocol}.

\subsubsection{Quantum-inspired model}
\label{sec:quantum-model}
\begin{figure}[htbp]
\centering
\resizebox{\textwidth}{!}{\input{figures/quantum_pipeline.tikz}}
\caption{Pipeline of the quantum-inspired diffusion model. \textbf{(a) Forward process and training.} Each pixel intensity $v$ is angle-encoded into a qubit pure state $\ket{\psi_v}=R_Y(\theta(v))\ket{0}$; a depolarizing channel parameterised by the timestep $t$ contracts the Bloch vector towards the maximally mixed state $\Ident/2$; a Born-rule measurement, simulated by $\mathrm{Binomial}(\nshots,P(\ket{1}))$ sampling, yields the corrupted pixel $x_t$; the U-Net $f_\theta(x_t,t)$ predicts the clean image $\hat{x}_0$, which is compared against $x_0$ via the MSE loss. \textbf{(b) Reverse inference.} Starting from a discrete Binomial prior at $t=T$, the network iterates $\hat{x}_0\leftarrow f_\theta(x_t,t)$; below the threshold $t_{\mathrm{stop}}$ the loop returns $\hat{x}_0$ directly, otherwise one of the two Cold-Diffusion-inspired restoration rules of Algorithms~\ref{alg:naive}--\ref{alg:improved} advances the state to $t_{\mathrm{next}}=t-\Delta t$.}
\label{fig:quantum-pipeline}
\end{figure}
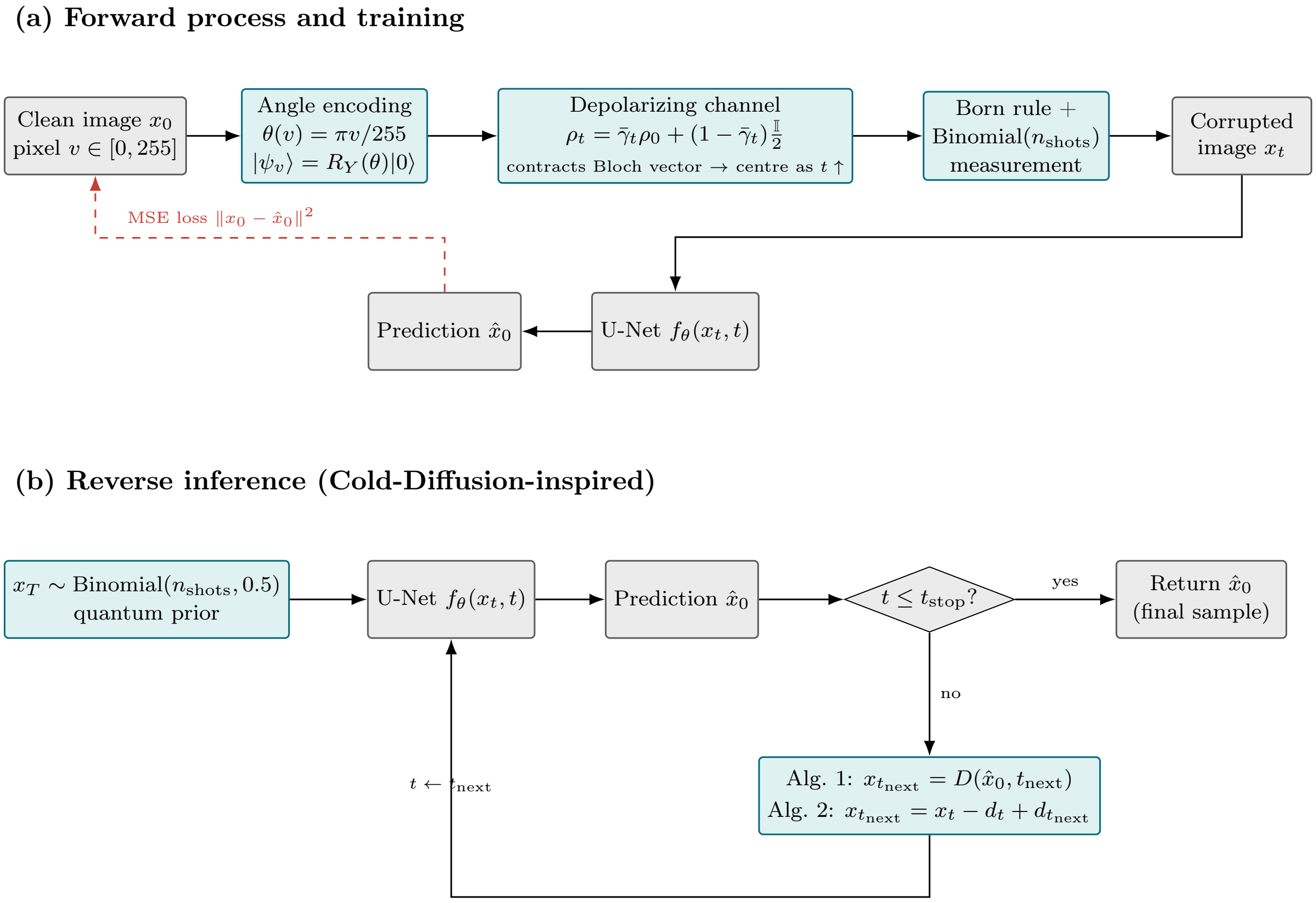

The proposed quantum-inspired model reformulates the forward corruption process through a classical simulation of open quantum-system dynamics, while retaining the same U-Net as reconstruction network. Rather than adding Gaussian noise, each pixel intensity is mapped to a single-qubit state and degraded by a depolarizing channel towards the maximally mixed state. Figure~\ref{fig:quantum-pipeline} summarises the resulting pipeline, from pixel encoding through corruption and measurement to U-Net training, and the reverse, Cold-Diffusion-inspired inference loop detailed at the end of this subsection.

Pixels are transformed into qubits. In particular, for an RGB image of size $H\times W\times C$ ($C=3$), encoding is performed independently for each spatial coordinate and colour channel. A discrete intensity $v\in[0,255]$ is mapped to a polar angle through the linear transformation $\theta(v)=\pi v/255$, and the corresponding pure state is obtained by applying $R_Y(\theta)$ to $\ket{0}$:
\begin{equation}
\ket{\psi_v} = \cos\!\left(\tfrac{\theta}{2}\right)\ket{0} + \sin\!\left(\tfrac{\theta}{2}\right)\ket{1},
\qquad
\rho_0 = \ket{\psi_v}\bra{\psi_v}.
\end{equation}
Thus, $v=0$ (black) maps to the north pole of the Bloch sphere ($\ket{0}$) and $v=255$ (white) to the south pole ($\ket{1}$), with intermediate channel intensities mapped to the corresponding latitudes.

\begin{figure}[htbp] 
\centering 
\includegraphics[width=0.92\textwidth]{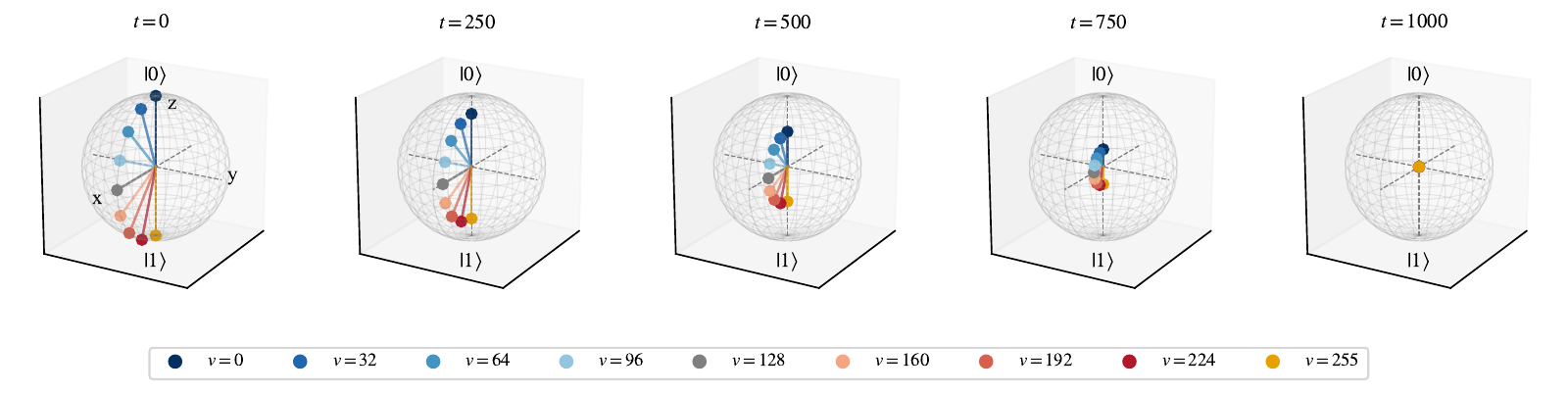} 
\caption{Geometric interpretation of the depolarizing channel. The Bloch vectors associated with pixel-intensity states are progressively contracted towards the centre of the Bloch sphere, corresponding to convergence towards the maximally mixed state.} 
\label{fig:bloch-depolarizing} 
\end{figure}

The forward process consists in a depolarizing channel.
Applying a local depolarizing step with probability $p_t$ to $\rho_{t-1}$ gives $\rho_t=(1-p_t)\rho_{t-1}+p_t\,\Ident/2$. Expanding recursively from $\rho_0$ and using that $\Ident/2$ is an invariant fixed point of the channel yields a closed-form interpolation
\begin{equation}
\rho_t = \gbar_t\,\rho_0 + (1-\gbar_t)\,\frac{\Ident}{2},
\qquad
\gbar_t \equiv \prod_{s=1}^{t}(1-p_s),
\end{equation}
where $\gbar_t$ is the accumulated information-retention coefficient. Instead of proposing a per-step schedule and deriving the cumulative curve, we impose the global trajectory directly:
\begin{equation}
\gbar_t = 1 - \frac{t}{T},\qquad t\in\{0,1,\dots,T\},\quad T=1000,
\end{equation}
This linear schedule was chosen as the simplest monotonic trajectory satisfying the required boundary conditions, without introducing additional schedule-specific assumptions. It exactly satisfies $\gbar_0=1$ (the original signal is preserved, $\rho_0$) and $\gbar_T=0$ (the state reaches the maximally mixed state \(\Ident/2\) and no longer depends on the initial state). The implicit per-step depolarization rates $p_s$ are uniquely determined by the cumulative product. Figure~\ref{fig:bloch-depolarizing} provides the corresponding geometric interpretation: as the depolarizing process progresses, the Bloch vector contracts towards the centre of the sphere, which represents the maximally mixed state.

\begin{figure}[htbp] 
\centering 

\begin{subfigure}[b]{0.95\textwidth} 
\centering 

\includegraphics[width=0.95\textwidth]{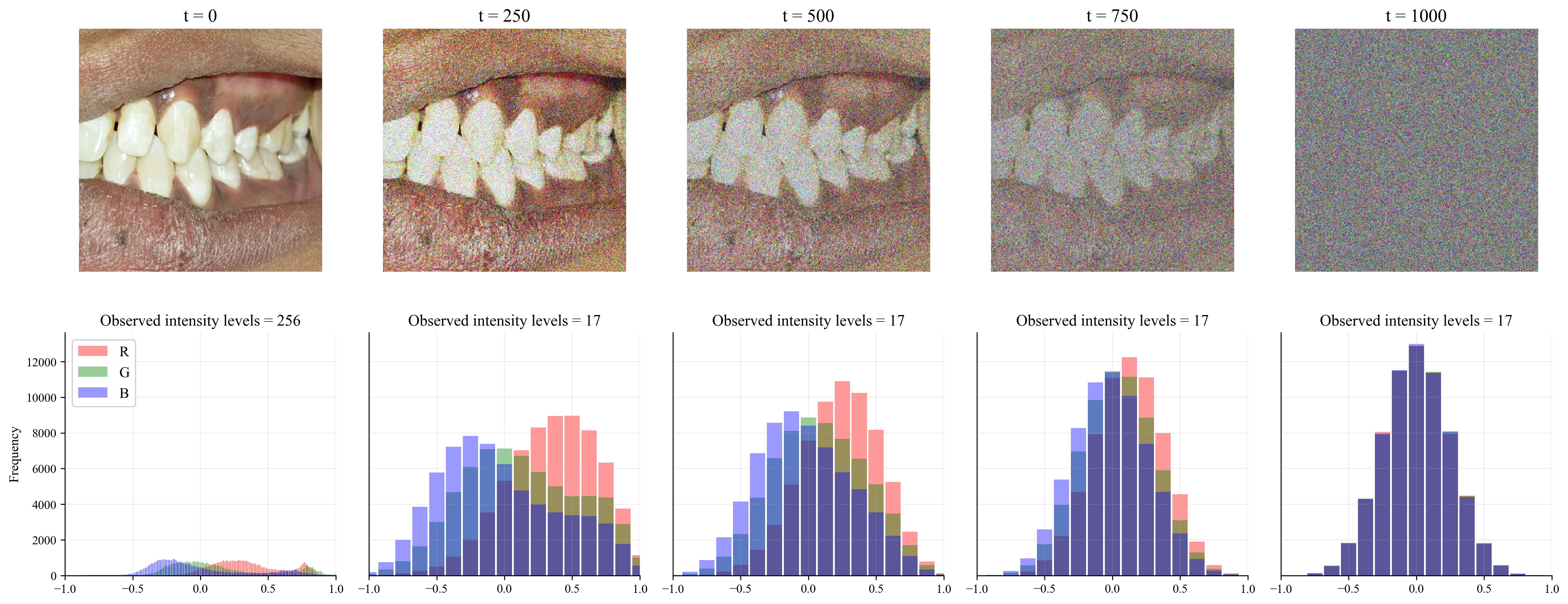} \caption{$\nshots=16$.} 
\label{fig:nshots16-corruption} 
\end{subfigure} \vspace{0.6em} 

\begin{subfigure}[b]{0.95\textwidth} 
\centering 
\includegraphics[width=0.95\textwidth]{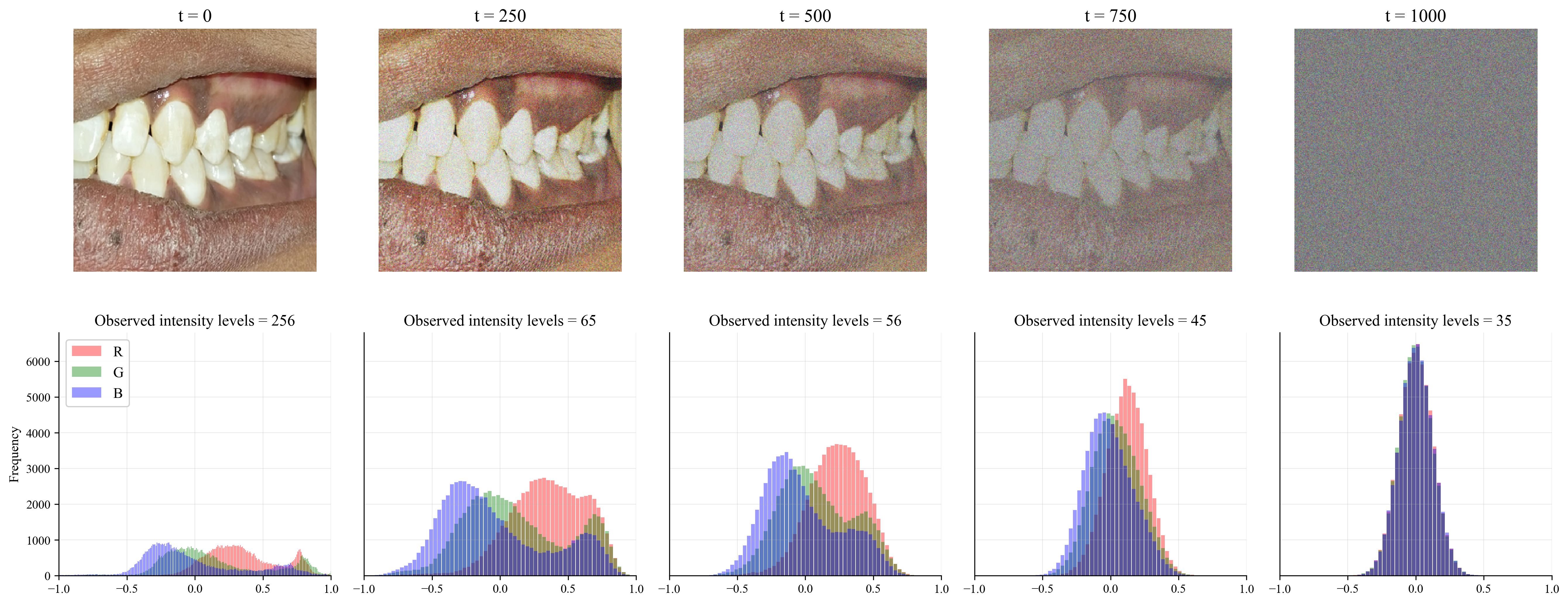} 
\caption{$\nshots=64$.} 
\label{fig:nshots64-corruption}
\end{subfigure}

\caption{Effect of finite-shot measurement on the forward depolarizing-channel corruption. Each row shows the progressive degradation of an intraoral image and the associated RGB intensity histograms. The number of shots controls both the granularity of the discrete pixel-value support and the amount of measurement variability. The reported observed intensity levels correspond to the values appearing in the finite image sample at each timestep, and can therefore be smaller than the theoretical support of $\nshots+1$ possible values.} 
\label{fig:nshots-corruption} 
\end{figure}

To map the mixed state $\rho_t$ back to a numerical value processable by a classical network, a projective measurement in the computational basis is simulated. The probability of the excited outcome is obtained analytically from the Born rule:
\begin{equation}
P(\ket{1}\mid v,t) = \Tr\!\big(\ket{1}\bra{1}\,\rho_t\big)
= \gbar_t \sin^2\!\left(\tfrac{\theta}{2}\right) + \frac{1-\gbar_t}{2}.
\end{equation}
A finite number of measurement repetitions ($\nshots$, the shot count) is simulated by drawing $k\sim\mathrm{Binomial}(\nshots, P(\ket{1}\mid v,t))$ and rescaling the empirical frequency $k/\nshots$ to the normalised range $[-1,1]$. The shot count controls the measurement variance, which decreases as $\nshots$ increases, and determines the discrete support of admissible per-pixel states ($\nshots+1$ possible values); three configurations, $\nshots\in\{16,32,64\}$, were compared. Figure~\ref{fig:nshots-corruption} illustrates the effect of the finite-shot measurement process for two representative configurations. Lower shot counts produce a coarser discrete support and more abrupt intensity transitions, whereas larger shot counts yield a denser approximation of the underlying Born-rule probabilities.

During training, the U-Net receives $x_t$ together with the temporal embedding and learns to reconstruct the clean image $\xhat_0$ directly, minimising the MSE against $x_0$.

Because the prior is discrete, $x_T\sim\mathrm{Binomial}(\nshots,0.5)$ (rescaled to $[-1,1]$) and the forward degradation $D(x_0,t)$ is a stochastic function of the pixel value itself rather than an additive, independent noise tensor, there is no residual $\epsilon$ to subtract at inference time: the standard DDPM and DDIM samplers cannot be applied to this model. Instead, inference is built around a network that predicts the clean image directly, $\xhat_0\leftarrow f_\theta(x_t,t)$, and reverse sampling proceeds with a temporal skip $\Delta t$ (to accelerate inference) and an early-stopping threshold $t_{\mathrm{stop}}$: when $t\le t_{\mathrm{stop}}$, the loop returns the last clean prediction $\xhat_0$ directly, avoiding the degradation of sample quality observed when the reverse trajectory is forced too close to $t=0$. To turn this prediction into a full reverse trajectory, we adapt the two generic restoration algorithms of the Cold Diffusion framework \cite{bansal2022colddiff} (Section~\ref{sec:cold-diffusion}) to the quantum forward operator $D$. The source code is available at \url{https://github.com/Ada-Nuevalos/quantum-channel-diffusion-oral-cancer}.

Both algorithms share the same predict-and-stop logic and differ only in how the next state is produced. Experiments were run in Python 3.12.3 with PyTorch 2.8.0 (CUDA 12.8), Diffusers 0.36.0, TorchMetrics 1.8.2 and OpenCLIP 3.3.0, on a single NVIDIA RTX 4060~Ti (16\,GB) GPU. 

\begin{itemize}[leftmargin=1.4em]
\item Algorithm~\ref{alg:naive}: direct sampling with quantum re-noising. Adapted from the naive restoration of \cite{bansal2022colddiff}), at each step the U-Net predicts $\xhat_0$ from the current $x_t$; if $t>t_{\mathrm{stop}}$, the quantum forward operator is re-applied to this clean prediction at $t_{\mathrm{next}}=t-\Delta t$, generating an entirely new corrupted tensor $x_{t_{\mathrm{next}}}=D(\xhat_0,t_{\mathrm{next}})$ that replaces the current state.

\begin{algorithm}[htbp]
\caption{Direct sampling with quantum re-noising (Cold Diffusion \emph{Naive}, adapted)}
\label{alg:naive}
\begin{algorithmic}[1]
\Require $f_\theta$ (U-Net), $\Delta t$ (skip), $t_{\mathrm{stop}}$ (stopping threshold), $\nshots$, $T=1000$
\Ensure Final synthetic sample $\xhat_0$
\State $x_T \sim \mathrm{Binomial}(\nshots,0.5)$ rescaled to $[-1,1]$ \Comment{quantum prior}
\For{$t = T, T-\Delta t, T-2\Delta t, \dots \ge t_{\mathrm{stop}}$}
    \State $\xhat_0 \leftarrow f_\theta(x_t,t)$ \Comment{clean prediction at the current step}
    \If{$t \le t_{\mathrm{stop}}$}
        \State \Return $\xhat_0$ \Comment{early stop}
    \EndIf
    \State $t_{\mathrm{next}} \leftarrow t - \Delta t$
    \State $x_{t_{\mathrm{next}}} \leftarrow D(\xhat_0, t_{\mathrm{next}})$ \Comment{stochastic forward re-noising}
    \State $x_t \leftarrow x_{t_{\mathrm{next}}}$
\EndFor
\State \Return $\xhat_0$
\end{algorithmic}
\end{algorithm}

\item Algorithm~\ref{alg:improved}: corrected sampling. Adapted from the improved restoration of \cite{bansal2022colddiff}). The same prediction and early-stopping logic is used, but the update rule is changed to curb accumulated restoration error: the deterministic, expected degradations at the current and next steps, $d_t=\mathbb{E}[D(\xhat_0,t)]$ and $d_{t_{\mathrm{next}}}=\mathbb{E}[D(\xhat_0,t_{\mathrm{next}})]$, are computed from the Born-rule expectation, and the state is advanced by $x_{t_{\mathrm{next}}}=x_t-d_t+d_{t_{\mathrm{next}}}$. Because $x_t$ is kept as the reference rather than discarded, this correction continuously compensates for the network's prediction drift instead of resampling from scratch at every step.

\begin{algorithm}[htbp]
\caption{Corrected sampling (Cold Diffusion \emph{Improved}, adapted)}
\label{alg:improved}
\begin{algorithmic}[1]
\Require $f_\theta$ (U-Net), $\Delta t$ (skip), $t_{\mathrm{stop}}$ (stopping threshold), $\nshots$, $T=1000$
\Ensure Final synthetic sample $\xhat_0$
\State $x_T \sim \mathrm{Binomial}(\nshots,0.5)$ rescaled to $[-1,1]$ \Comment{quantum prior}
\For{$t = T, T-\Delta t, T-2\Delta t, \dots \ge t_{\mathrm{stop}}$}
    \State $\xhat_0 \leftarrow f_\theta(x_t,t)$ \Comment{clean prediction at the current step}
    \If{$t \le t_{\mathrm{stop}}$}
        \State \Return $\xhat_0$ \Comment{early stop}
    \EndIf
    \State $t_{\mathrm{next}} \leftarrow t - \Delta t$
    \State $d_t \leftarrow \mathbb{E}[D(\xhat_0, t)]$ \Comment{deterministic degradation, current step}
    \State $d_{t_{\mathrm{next}}} \leftarrow \mathbb{E}[D(\xhat_0, t_{\mathrm{next}})]$ \Comment{deterministic degradation, next step}
    \State $x_{t_{\mathrm{next}}} \leftarrow x_t - d_t + d_{t_{\mathrm{next}}}$ \Comment{analytic trajectory correction}
    \State $x_t \leftarrow x_{t_{\mathrm{next}}}$
\EndFor
\State \Return $\xhat_0$
\end{algorithmic}
\end{algorithm}

\end{itemize}

\subsection{Evaluation protocol of generative models}
\label{sec:evaluation_protocol}
Generative image quality is commonly assessed with distributional metrics that compare feature statistics of real and generated sets. The Fr\'echet Inception Distance (FID) models Inception features as multivariate Gaussians and computes their Fr\'echet distance \cite{heusel2017}; the Kernel Inception Distance (KID) estimates the squared maximum mean discrepancy (MMD) between the same features with a polynomial kernel, providing an unbiased estimator that behaves better on small samples \cite{binkowski2018,gretton2012}. The CLIP-MMD (CMMD) metric replaces Inception features by CLIP embeddings and applies an MMD estimator with a Gaussian kernel, mitigating known biases of FID \cite{jayasumana2024}. Lower values indicate closer agreement between the generated and reference distributions.

Because these distributional metrics are sensitive to sample size, particularly in small medical datasets, they were estimated using a bootstrap resampling protocol. In each iteration, the number of generated images was matched to the number of real images in the corresponding data partition. Results are reported as the mean and standard deviation over 50 iterations.

\section{Results and discussion}
\label{sec:results}

\subsection{Classical model}

\subsubsection{Pre-training} 
\begin{figure}[htbp]
    \centering
    \begin{subfigure}[t]{0.49\textwidth}
        \centering
        \includegraphics[width=\linewidth] {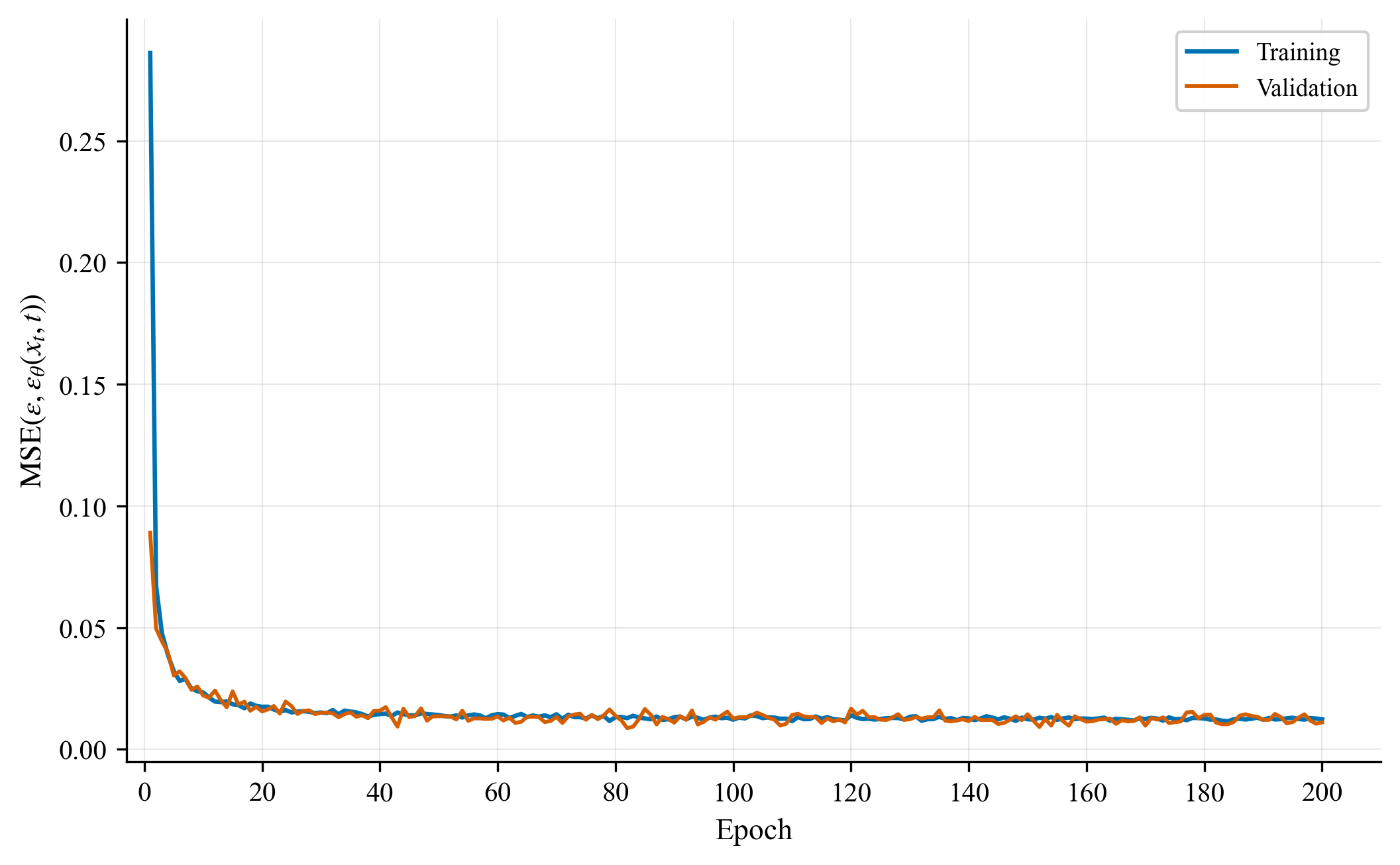}
        \caption{MSE loss.}
        \label{fig:classical-pretraining-loss}
    \end{subfigure}
    \hfill
    \begin{subfigure}[t]{0.49\textwidth}
        \centering
        \includegraphics[width=\linewidth] {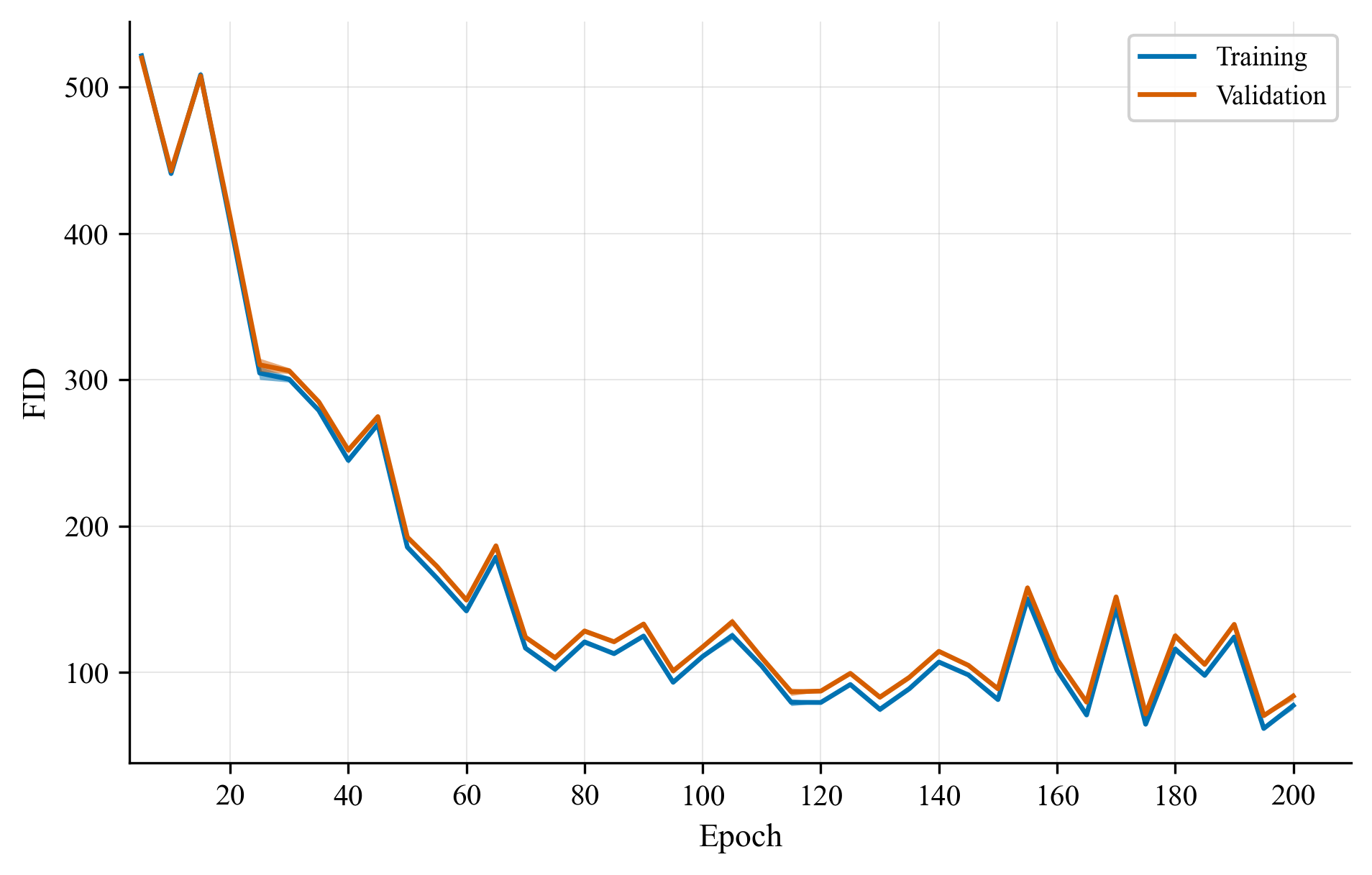}
        \caption{FID.}
        \label{fig:classical-pretraining-fid}
    \end{subfigure}
    \caption{Evolution of the training and validation metrics during pre-training of the classical model on general intraoral images: (a) MSE loss and (b) FID.}
    \label{fig:classical-pretraining-dynamics}
\end{figure}

The forward process behaved as expected, progressively degrading anatomical information into Gaussian noise by \(t=T\). As shown in Figure~\ref{fig:classical-pretraining-dynamics} (a), the training loss decreased rapidly during the first epochs and then stabilised, with no clear divergence between training and validation curves. Although the MSE loss plateaued relatively early, the distributional metrics continued to improve later in training, suggesting that sample quality was not fully captured by the denoising loss alone, as illustrated for FID in Figure~\ref{fig:classical-pretraining-dynamics} (b). Checkpoint 195 was selected as the pre-trained base model, as it provided the best overall validation behaviour across the monitored distributional metrics. Table~\ref{tab:classical-pretrain} reports the corresponding scores; test values remain close to validation, suggesting consistent behaviour across partitions.

\begin{table}[htbp]
\centering
\caption{Distributional metrics of the pre-trained classical model (epoch 195). Values are mean\,$\pm$\,std. Multiplicative factors indicate the scale of the reported KID and CMMD values.}
\label{tab:classical-pretrain}
\begin{tabular}{lccc}
\toprule
Metric & Training & Validation & Test \\
\midrule
FID                 & $61.83\pm0.55$ & $70.59\pm0.54$ & $70.38\pm0.53$ \\
KID ($\times10^{-2}$)  & $3.57\pm0.03$  & $3.77\pm0.03$  & $3.68\pm0.03$ \\
CMMD ($\times10^{-4}$) & $4.71\pm0.01$  & $4.87\pm0.01$  & $4.85\pm0.01$\\
\bottomrule
\end{tabular}
\end{table}

\subsubsection{Adaptation to the oral cancer domain.} Fine-tuning adapted the pre-trained model to the pathological domain while preserving the general intraoral structure learned during pre-training. Table~\ref{tab:classical-ft} summarises the bootstrap evaluation of the fine-tuned model using 4{,}000 generated images and DDPM sampling with 200 reverse steps. Absolute metric values are substantially higher than in the pre-training domain, reflecting the greater heterogeneity and scarcity of the clinical dataset. FID shows larger cross-partition variation, consistent with its known sensitivity to small sample sizes, whereas KID and CMMD exhibit smaller differences across partitions. The consistency between validation and test values suggests that the reported performance is not driven by a single data split.

\begin{table}[htbp]
\centering
\caption{Distributional evaluation of the classical model fine-tuned on the oral cancer domain (bootstrap over 4{,}000 generated images; DDPM, 200 steps). Values are mean\,$\pm$\,std.}
\label{tab:classical-ft}
\begin{tabular}{lccc}
\toprule
Metric & Training & Validation & Test \\
\midrule
FID                 & $141.94\pm1.91$ & $202.25\pm4.25$ & $199.15\pm4.22$\\
KID ($\times10^{-1}$)  & $1.05\pm0.03$   & $1.09\pm0.08$   & $1.14\pm0.07$\\
CMMD ($\times10^{-3}$) & $1.48\pm0.04$   & $1.56\pm0.08$   & $1.57\pm0.07$\\
\bottomrule
\end{tabular}
\end{table}

\subsection{Quantum-inspired model}
\label{sec:results-quantum}

\subsubsection{Pre-training and shot count}
Three shot configurations, \(\nshots\in\{16,32,64\}\), were compared to analyse the effect of measurement granularity and sampling variance on the quantum-inspired forward process. Table~\ref{tab:quantum-pretrain} reports the best validation checkpoint obtained for each configuration. Among the tested settings, \(\nshots=16\) achieved the lowest validation FID at epoch 135, whereas \(\nshots=64\) obtained slightly better KID and CMMD values. The KID difference between both configurations was small, and the \(\nshots=16\) model reached its selected checkpoint earlier while preserving coherent qualitative behaviour. Therefore, \(\nshots=16\) was retained for fine-tuning as the most challenging and discretised configuration, rather than as the configuration that dominated every metric.

\begin{table}[htbp]
\centering
\caption{Best validation results of the pre-trained quantum-inspired model for each shot count. Values are mean\,$\pm$\,std.; multiplicative factors indicate the scale of KID and CMMD.}
\label{tab:quantum-pretrain}
\begin{tabular}{lccc}
\toprule
Metric & $\nshots=16$ (ep.\ 135) & $\nshots=32$ (ep.\ 180) & $\nshots=64$ (ep.\ 185) \\
\midrule
FID                 & $93.43\pm1.31$ & $105.24\pm0.24$ & $102.43\pm0.89$ \\
KID ($\times10^{-2}$) & $6.49\pm0.06$ & $8.22\pm0.12$ & $6.40\pm0.07$   \\
CMMD ($\times10^{-4}$) & $6.78\pm0.10$ & $10.76\pm0.06$ & $6.07\pm0.05$   \\
\bottomrule
\end{tabular}
\end{table}

\subsubsection{Inference behaviour}
Both Cold-Diffusion-inspired restoration rules described in Section~\ref{sec:quantum-model} were evaluated using different temporal step sizes $\Delta t$ and stopping thresholds $t_{\mathrm{stop}}$. Algorithm~\ref{alg:naive} (direct re-noising) was sensitive to the number of successive reverse updates. Small temporal steps favoured the progressive accumulation of restoration errors, whereas larger steps delayed this deterioration by reducing the number of U-Net evaluations. However, artefacts still appeared when the trajectory was extended to its final steps, indicating the importance of early stopping for this procedure.

Algorithm~\ref{alg:improved} (corrected sampling) produced smoother and more stable trajectories by updating the current sample from the difference between consecutive deterministic degradation estimates. This correction limited error propagation and allowed the use of smaller temporal steps, providing a more gradual evolution without the pronounced artefact accumulation observed with direct re-noising.

Figure~\ref{fig:inference_trajectories} illustrates these behaviours for two representative step sizes, $\Delta t=5$ and $\Delta t=25$. With Algorithm~\ref{alg:naive}, small steps lead to a pronounced accumulation of artefacts as the trajectory progresses, while larger steps reduce, but do not eliminate, this degradation. Stopping the reverse trajectory before $t=0$ therefore preserves a more stable prediction for both step sizes. In contrast, Algorithm~\ref{alg:improved} maintains a stable prediction for both step sizes, with $\Delta t=5$ yielding a more gradual reverse trajectory.

\newcommand{\trajectoryrow}[2]{%
    \parbox[c][0.105\textwidth][c]{0.09\textwidth}{%
        \centering
        $#1$%
    } &
    \raisebox{-0.5\height}{\includegraphics[width=0.105\textwidth]{#2/x0_1000.png}} &
    \raisebox{-0.5\height}{\includegraphics[width=0.105\textwidth]{#2/x0_950.png}} &
    \raisebox{-0.5\height}{\includegraphics[width=0.105\textwidth]{#2/x0_900.png}} &
    \raisebox{-0.5\height}{\includegraphics[width=0.105\textwidth]{#2/x0_800.png}} &
    \raisebox{-0.5\height}{\includegraphics[width=0.105\textwidth]{#2/x0_700.png}} &
    \raisebox{-0.5\height}{\includegraphics[width=0.105\textwidth]{#2/x0_600.png}} &
    \raisebox{-0.5\height}{\includegraphics[width=0.105\textwidth]{#2/x0_500.png}} &
    \raisebox{-0.5\height}{\includegraphics[width=0.105\textwidth]{#2/x0_0.png}} \\
}

\begin{figure}[!htbp]
    \centering

    \setlength{\tabcolsep}{1.2pt}
    \renewcommand{\arraystretch}{1}

    \textbf{(a) Algorithm 1: direct re-noising}
    \vspace{0.5mm}

    \begin{tabular}{c*{8}{c}}
        \scriptsize $t_{\mathrm{stop}}$ & \scriptsize 1000 & \scriptsize 950 & \scriptsize 900 & \scriptsize 800 & \scriptsize 700 & \scriptsize 600 & \scriptsize 500 & \scriptsize 0 \\[-1mm]
        \trajectoryrow{\Delta t=5}{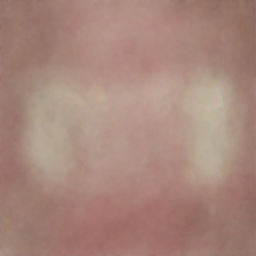}
        \trajectoryrow{\Delta t=25}{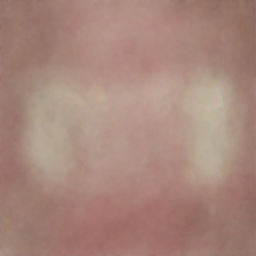}
    \end{tabular}

    \vspace{7mm}

    \textbf{(b) Algorithm 2: corrected sampling}
    \vspace{0.5mm}

    \begin{tabular}{c*{8}{c}}
        \scriptsize $t_{\mathrm{stop}}$ & \scriptsize 1000 & \scriptsize 950 & \scriptsize 900 & \scriptsize 800 & \scriptsize 700 & \scriptsize 600 & \scriptsize 500 & \scriptsize 0 \\[-1mm]
        \trajectoryrow{\Delta t=5}{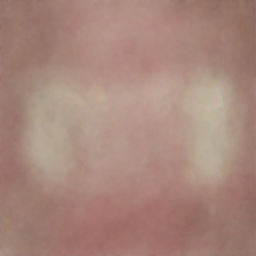}
        \trajectoryrow{\Delta t=25}{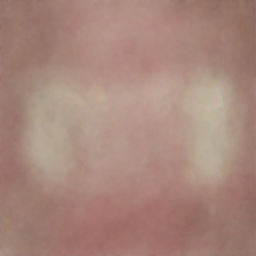}
    \end{tabular}

    \caption{Reverse trajectories obtained with the pre-trained quantum-inspired model using (a) Algorithm~1 (direct re-noising) and (b) Algorithm~2 (corrected sampling). Rows correspond to temporal step sizes $\Delta t=5$ and $\Delta t=25$, while columns show the predicted clean image $\hat{x}_0$ at different stopping thresholds $t_{\mathrm{stop}}$. All trajectories were initialised from the same fixed prior sample.}
    \label{fig:inference_trajectories}
\end{figure}

Based on the qualitative inspection and the distributional metrics obtained across the explored configurations, Algorithm~\ref{alg:improved} with $\Delta t=5$ and $t_{\mathrm{stop}}=500$ was selected for inference after fine-tuning and for the final clinical-domain evaluation. This configuration required 101 U-Net evaluations per generated image.

\subsubsection{Adaptation to the oral cancer domain}
Following pre-training, the quantum-inspired model was fine-tuned on the oral cancer dataset and evaluated using the inference configuration selected in the previous section. Table~\ref{tab:quantum-ft} reports the corresponding bootstrap evaluation based on 4{,}000 generated images, using Algorithm~\ref{alg:improved} with $\Delta t=5$ and $t_{\mathrm{stop}}=500$. As in the classical case, FID shows greater sensitivity to the small validation and test partitions, whereas KID and CMMD remain comparatively more stable. The consistency across partitions suggests stable behaviour under the evaluation protocol.

\begin{table}[htbp]
\centering
\caption{Distributional evaluation of the quantum-inspired model fine-tuned on the oral cancer domain using Algorithm~\ref{alg:improved} (\(\Delta t=5\), \(t_{\mathrm{stop}}=500\); bootstrap over 4{,}000 generated images). Values are mean\,$\pm$\,std.}
\label{tab:quantum-ft}
\begin{tabular}{lcccc}
\toprule
Metric & Training & Validation & Test  \\
\midrule
FID                 & $179.97\pm1.73$ & $227.25\pm3.83$ & $232.03\pm3.47$  \\
KID ($\times10^{-1}$)  & $1.79\pm0.03$   & $1.80\pm0.07$   & $1.96\pm0.06$    \\
CMMD ($\times10^{-3}$) & $2.17\pm0.04$   & $2.24\pm0.08$   & $2.26\pm0.08$    \\
\bottomrule
\end{tabular}
\end{table}

\subsection{Qualitative comparison against the real clinical domain}
\label{sec:qualitative}
\begin{figure}[htbp] 
\centering \begin{subfigure}[b]{\textwidth} 
\centering 
\includegraphics[width=0.9\textwidth]{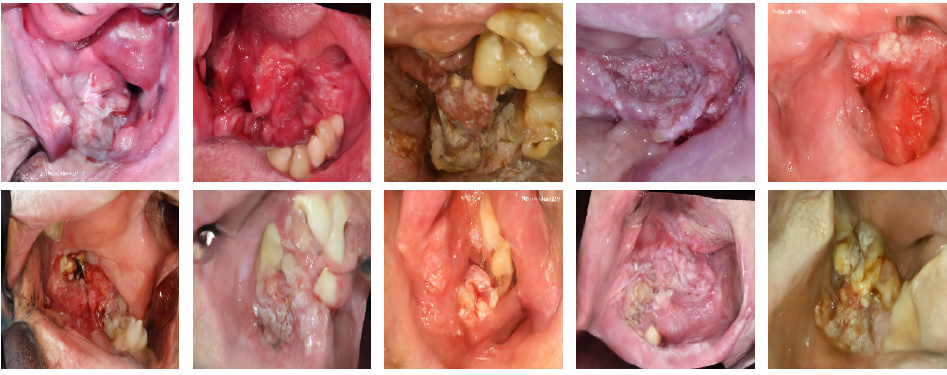} \caption{Generated by the classical model (Gaussian DDPM, 200 reverse steps).}
\label{fig:classical-samples} 
\end{subfigure} 

\vspace{0.6em} 

\begin{subfigure}[b]{\textwidth} 
\centering 
\includegraphics[width=0.9\textwidth]{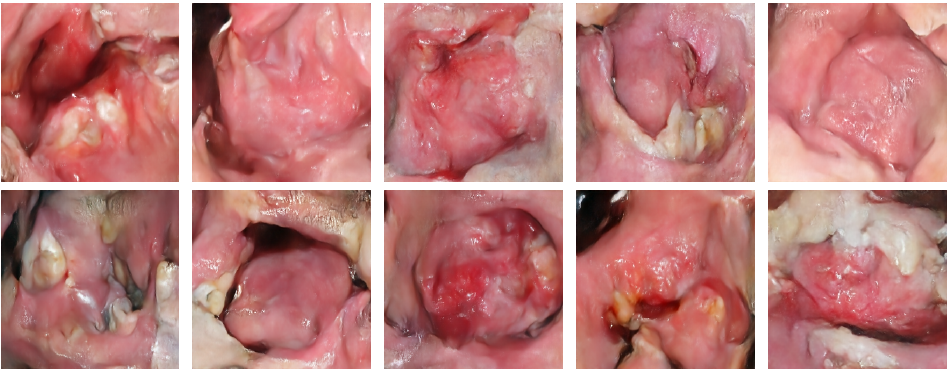} 
\caption{Generated by the quantum-inspired model (Algorithm~\ref{alg:improved}, $\Delta t=5$, $t_{\mathrm{stop}}=500$).} 
\label{fig:quantum-samples} 
\end{subfigure} 

\caption{Qualitative inspection of synthetic oral cancer lesion samples generated by both fine-tuned models. The classical model produces sharper local detail and more defined textures, whereas the quantum-inspired model preserves global anatomical organisation and chromatic coherence despite the coarser, discrete and pixel-value-dependent corruption process it learns to invert.} 
\label{fig:qualitative-comparison} 
\end{figure}

Figure~\ref{fig:qualitative-comparison} shows representative samples generated by the two fine-tuned models under their final inference configurations. This qualitative inspection is particularly relevant because the target domain is visually complex: oral cancer lesion images combine heterogeneous anatomical contexts, irregular lesion morphologies, variable chromatic patterns and surrounding structures such as mucosa, tongue, teeth and lips. As a result, the generative task requires not only producing visually coherent images, but also preserving plausible global organisation across a highly variable clinical domain. 

The classical model generates samples with sharper local detail, more clearly defined textures and smoother transitions between anatomical structures and lesion-like regions. This behaviour is consistent with its lower FID, KID and CMMD values. In contrast, the quantum-inspired model operates under a more constrained reverse problem: the corruption process is discrete, non-Gaussian and dependent on the original pixel value, and the reverse trajectory cannot rely on a standard DDPM or DDIM sampler. As a result, some generated samples appear smoother and less locally detailed than those of the classical reference. 

Despite these limitations, the quantum-inspired model preserves the main macroscopic structure of the clinical domain, including global anatomical organisation, chromatic coherence and lesion-like visual patterns. These qualitative observations support the quantitative results: the classical DDPM remains the stronger model in terms of visual fidelity, while the quantum-inspired approach is nevertheless able to generate coherent clinical-domain samples despite the complexity of both the target image distribution and the corruption process it learns to invert.

\subsection{Feasibility assessment of the quantum approach}
\label{sec:feasibility}
\begin{figure}[htbp] 
\centering 
\includegraphics[width=\textwidth]{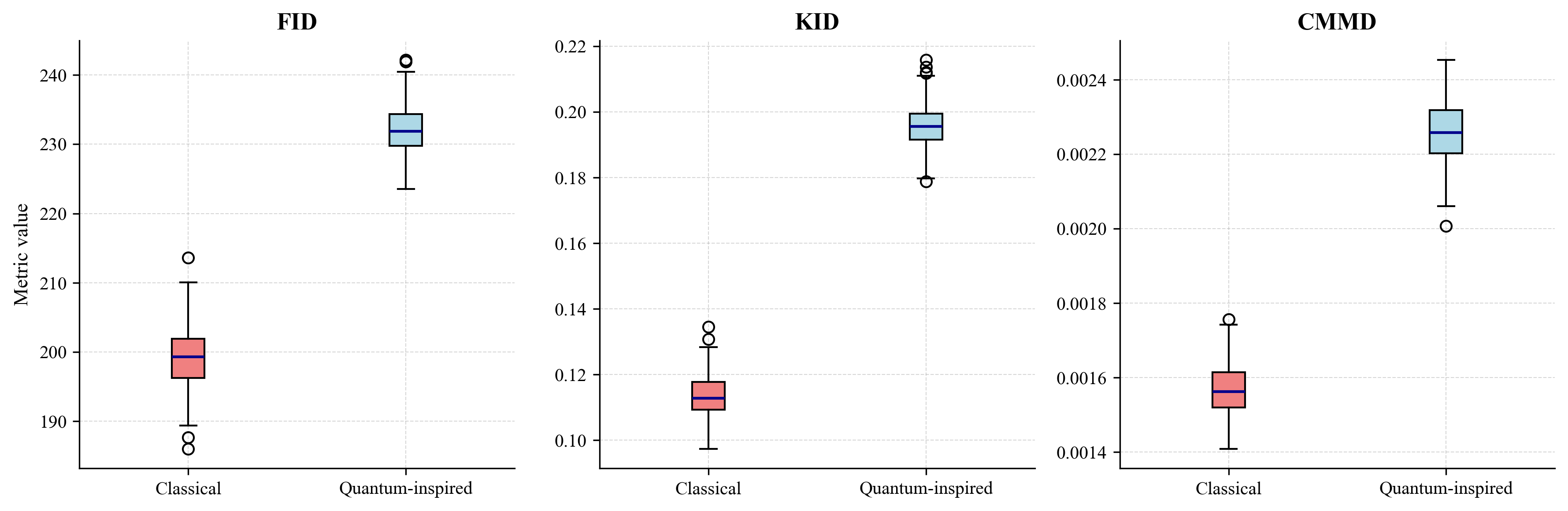} 
\caption{Bootstrap comparison on the test set between the fine-tuned classical and quantum-inspired models. Each boxplot summarises the distribution of FID, KID and CMMD values across the 50 bootstrap replicas. Lower values indicate closer agreement with the real test-set distribution.}
\label{fig:test-bootstrap-comparison} 
\end{figure}

The final quantitative comparison in the target oral cancer domain was performed between the fine-tuned classical and quantum-inspired models was performed on the test partition using the same bootstrap evaluation protocol as in the previous sections. Figure~\ref{fig:test-bootstrap-comparison} shows the bootstrap distributions of FID, KID and CMMD across the 50 resampling replicas.

The classical diffusion model obtains lower values across all three metrics, indicating a closer match to the empirical feature distributions captured by the evaluation protocol. The bootstrap distributions show a consistent separation between both models, with the quantum-inspired model yielding higher FID, KID and CMMD values. This quantitative gap is consistent with the different nature of the two generative processes: the classical model relies on a continuous Gaussian prior and a standard DDPM reverse process, whereas the quantum-inspired model starts from a discrete Binomial prior and must invert a stochastic, non-Gaussian and pixel-value-dependent degradation for which standard DDPM/DDIM samplers are not directly applicable.

From a purely quantitative perspective, the Gaussian DDPM remains the stronger model. This is expected given that it follows the standard formulation for image diffusion, with a continuous noise process and a well-established reverse sampler. The relevant question in this study, however, is not whether the quantum-inspired formulation surpasses the Gaussian reference, but whether a depolarizing-channel-based corruption process can be integrated into a functional generative pipeline for a real, heterogeneous and data-scarce clinical image domain. 
This establishes a foundation for an end-to-end quantum generative pipeline executed natively on quantum processors, where intrinsic hardware decoherence drives the forward corruption process and a parameterised quantum model handles the reverse denoising phase. Having demonstrated the viability of the forward trajectory via classical simulation, deploying this framework on physical quantum hardware with noise profiles matching our simulated channel represents a natural and advantageous next step.

The results support this feasibility claim. Despite the numerical gap, the quantum-inspired model resolves the reverse trajectory and generates samples that preserve the main macroscopic structure, chromatic organisation and lesion-like visual patterns of the target domain. This is particularly relevant given the complexity of the setting: the model must learn to invert a discrete, stochastic and pixel-value-dependent corruption process in a domain characterised by high anatomical, morphological and chromatic variability. 

In the selected inference configuration, the quantum-inspired sampler also required fewer U-Net evaluations than the classical DDPM configuration. With $\Delta t=5$ and $t_{\mathrm{stop}}=500$, the quantum-inspired model performs 101 reverse evaluations, yielding approximately $1.85$ s per image in our implementation, compared with approximately $3.8$ s for the classical DDPM with 200 reverse steps.

Overall, the classical DDPM provides the best performance on standard distributional metrics, while the quantum-inspired model demonstrates that a depolarizing-channel-based corruption process can serve as a viable forward mechanism within a diffusion-style generative framework. The feasibility result therefore applies to the complete pipeline studied here: the simulated quantum-channel corruption, the direct clean-image prediction objective and the Cold-Diffusion-inspired restoration procedure used to traverse the reverse trajectory.

\section{Conclusions and future work}
\label{sec:conclusions}
This study has investigated whether a corruption process derived from the dynamics of a depolarizing quantum channel can be used as the forward mechanism of a diffusion-style generative model for a real, visually complex and data-scarce clinical imaging problem. The motivation behind this question is the possibility of treating the noise inherent to quantum systems not only as a limitation, but also as a structured source of information degradation that could be incorporated into generative modelling. In particular, as a first step towards that idea, this work has evaluated a classically simulated depolarizing-channel corruption process for the synthesis of oral cancer lesion images. 

The classical diffusion model used as reference has confirmed that the experimental pipeline, based on a shared U-Net backbone, transfer learning and bootstrap-based evaluation, was able to produce coherent samples in the target clinical domain. Pre-training on general intraoral images followed by fine-tuning on oral cancer lesions proved important for both approaches, as it allowed the models to acquire general representations of the oral cavity before adapting to a much smaller and more heterogeneous pathological dataset. 

Compared with the classical reference, the quantum-inspired model obtained higher FID, KID and CMMD values, indicating a larger discrepancy with the empirical distribution of real images under the selected evaluation metrics. Nevertheless, the quantum-inspired model was able to generate structurally coherent and chromatically consistent samples, preserving the main macroscopic organisation of the oral-cancer image domain despite relying on a discrete, non-Gaussian and pixel-value-dependent corruption process. 

Therefore, these results show that a depolarizing-channel-based degradation can be integrated into a complete diffusion-style generative pipeline and inverted through Cold-Diffusion-inspired restoration algorithms. The relevance of this result lies not in outperforming the classical Gaussian formulation, but in demonstrating that a quantum-channel-based corruption process can function as an operational generative mechanism in a real clinical image domain. This supports the broader idea that quantum noise processes may define useful alternatives to conventional Gaussian corruption in diffusion models. Toward the broader objective of an end-to-end QML diffusion architecture, future research will focus on developing a parameterized quantum model for the reverse denoising phase, thereby enabling a fully quantum-native generative pipeline.

Future work should also deepen the formulation of the quantum corruption process, including alternative parameterisations of the depolarizing channel and other noise channels relevant to NISQ devices. Further improvements may also come from refining the reverse sampling procedure, exploring alternative restoration algorithms, improving checkpoint-selection strategies, and testing architectures better adapted to non-Gaussian corruptions. A central long-term direction is to move from classical emulation to execution on real quantum hardware, where the physical noise of the device itself could participate in the generative process.

\section*{Acknowledgements}
This work was partially supported by the Spanish Ministry of Science, Innovation and Universities and the European Regional Development Fund [PID2022-138398OB-I00 / AEI / 10.13039/501100011033 / FEDER, EU], and by the Generalitat Valenciana through the QUARTINTELL project (Quantum Artificial Intelligence: theoretical development and practical applications) [CIAICO/2024/111].


\end{document}

%% file: figures/quantum_pipeline.tikz
\begin{tikzpicture}[
    font=\scriptsize,
    node distance=6mm,
    box/.style={draw, rounded corners=1.5pt, align=center, minimum height=10mm, inner sep=3pt, line width=0.6pt},
    qbox/.style={box, fill=qtealbg, draw=qteal},
    cbox/.style={box, fill=cgraybg, draw=cgray},
    lossarrow/.style={-{Latex[length=2mm]}, draw=qaccent, dashed, line width=0.6pt},
    flow/.style={-{Latex[length=2mm]}, line width=0.6pt},
    panellabel/.style={font=\bfseries\small, anchor=west}
]

\node[panellabel] (labA) at (0,0) {(a) Forward process and training};

\node[cbox, minimum width=20mm, below=10mm of labA.west, anchor=north west] (x0) {Clean image $x_0$\\[1pt]pixel $v\in[0,255]$};
\node[qbox, minimum width=24mm, right=7mm of x0] (enc) {Angle encoding\\[1pt]$\theta(v)=\pi v/255$\\[1pt]$\ket{\psi_v}=R_Y(\theta)\ket{0}$};
\node[qbox, minimum width=27mm, right=9mm of enc] (dep) {Depolarizing channel\\[1pt]$\rho_t=\gbar_t\rho_0+(1-\gbar_t)\tfrac{\Ident}{2}$\\[2pt]{\tiny contracts Bloch vector $\to$ centre as $t\uparrow$}};
\node[qbox, minimum width=24mm, right=9mm of dep] (meas) {Born rule +\\[1pt]$\mathrm{Binomial}(\nshots)$\\[1pt]measurement};
\node[cbox, minimum width=18mm, right=8mm of meas] (xt) {Corrupted\\image $x_t$};
\node[cbox, minimum width=20mm, below=14mm of dep] (unet) {U-Net $f_\theta(x_t,t)$};
\node[cbox, minimum width=18mm, left=9mm of unet] (xhat) {Prediction $\hat{x}_0$};

\draw[flow] (x0) -- (enc);
\draw[flow] (enc) -- (dep);
\draw[flow] (dep) -- (meas);
\draw[flow] (meas) -- (xt);
\draw[flow] (xt.south) -- ++(0,-8mm) -| (unet.north);
\draw[flow] (unet) -- (xhat);
\draw[lossarrow] (xhat.north) -- ++(0,7mm) -| node[pos=0.32,above,font=\tiny,text=qaccent]{MSE loss $\|x_0-\hat{x}_0\|^2$} (x0.south);

\node[panellabel] (labB) at (0,-60mm) {(b) Reverse inference (Cold-Diffusion-inspired)};

\node[qbox, minimum width=24mm, below=10mm of labB.west, anchor=north west] (prior) {$x_T\sim\mathrm{Binomial}(\nshots,0.5)$\\[1pt]quantum prior};
\node[cbox, minimum width=20mm, right=10mm of prior] (unet2) {U-Net $f_\theta(x_t,t)$};
\node[cbox, minimum width=18mm, right=9mm of unet2] (xhat2) {Prediction $\hat{x}_0$};
\node[diamond, draw, fill=cgraybg, aspect=2.6, align=center, right=11mm of xhat2, inner sep=1pt, font=\scriptsize] (dec) {$t\le t_{\mathrm{stop}}$?};
\node[cbox, minimum width=22mm, right=13mm of dec] (ret) {Return $\hat{x}_0$\\[1pt](final sample)};
\node[qbox, minimum width=34mm, below=16mm of dec] (branch) {Alg.~1: $x_{t_{\mathrm{next}}}=D(\hat{x}_0,t_{\mathrm{next}})$\\[2pt]Alg.~2: $x_{t_{\mathrm{next}}}=x_t-d_t+d_{t_{\mathrm{next}}}$};

\draw[flow] (prior) -- (unet2);
\draw[flow] (unet2) -- (xhat2);
\draw[flow] (xhat2) -- (dec);
\draw[flow] (dec) -- node[pos=0.5,above,font=\tiny]{yes} (ret);
\draw[flow] (dec) -- node[pos=0.5,right,font=\tiny]{no} (branch);
\draw[flow] (branch.south) -- ++(0,-8mm) -| node[pos=0.75,below,font=\tiny]{$t\leftarrow t_{\mathrm{next}}$} (unet2.south);

\end{tikzpicture}